\documentclass[11pt,letterpaper]{codeworld_preprint}

\usepackage{xspace}
\usepackage{xcolor}
\usepackage{tikz}
\usepackage{cite}
\usepackage{amsmath,amssymb}
\usepackage{booktabs}
\usepackage{graphicx}
\usepackage{balance}
\graphicspath{{figures/}}

\newif\iftcbstub
\IfFileExists{tcolorbox.sty}{%
  \IfFileExists{tikzfill.image.sty}{%
    \usepackage{tcolorbox}%
    \tcbuselibrary{most}%
    \tcbstubfalse
  }{%
    \tcbstubtrue
  }%
}{%
  \tcbstubtrue
}
\iftcbstub
  \newenvironment{tcolorbox}[1][]{\begin{minipage}{\linewidth}}{\end{minipage}}
  \newcommand{\tcbuselibrary}[1]{}
  \NewDocumentCommand{\newtcolorbox}{O{}mO{0}om}{%
    \newenvironment{#2}[1][]{%
      \par\medskip\noindent\begin{minipage}{\linewidth}%
      \rule{\linewidth}{0.8pt}\par\nobreak\smallskip
      \def\tcbstubtitle{##1}%
      \ifx\tcbstubtitle\empty\else{\noindent\bfseries ##1\par\smallskip}\fi
    }{%
      \par\smallskip\rule{\linewidth}{0.8pt}%
      \end{minipage}\par\medskip
    }%
  }
\fi
\usepackage[skip=2pt]{caption}
\usepackage{colortbl}

\definecolor{introbg}{RGB}{0,128,128}
\definecolor{titlebg}{RGB}{100,22,72}
\definecolor{probg}{RGB}{0,28,128}

\newcommand{\todo}[1]{{\color{red}\bfseries [[TODO: #1]]}}

\newif\ifshowrevnotes
\showrevnotestrue

\newcommand{\revnoteseen}[1]{}

\newcommand{\paper}{Ban, Restrict, or Permit? How AI Contribution Policies Shape Open-Source Workflows and Contributor Engagement}

\newcommand{\ie}{\textit{i.e.,}\xspace}

\newcommand{\eg}{\textit{e.g.,}\xspace}

\newtcolorbox{mission}[1][]{
  breakable,
  enhanced,
  arc=0pt,
  outer arc=0pt,
  colframe=introbg,
  colback=introbg!05,
  overlay unbroken and first={
    \node[
      draw=introbg,
      fill=introbg,
      rotate=0,
      anchor=north west,
      text=white,
      font=\bfseries
    ]
    at (frame.north west)  
    {#1};
  }
}

\newtcolorbox{summary}[1][]{
  breakable,
  enhanced,
  arc=0pt,
  outer arc=0pt,
  colframe=titlebg,
  colback=titlebg!05,
  overlay unbroken and first={
    \node[
      draw=titlebg,
      fill=titlebg,
      rotate=0,
      anchor=north west,
      text=white,
      font=\bfseries
    ]
    at (frame.north west)  
    {#1};
  }
}

\newtcolorbox{usecase}[1][]{
  breakable,
  enhanced,
  arc=0pt,
  outer arc=0pt,
  colframe=titlebg,
  colback=titlebg!05,
  overlay unbroken and first={
    \node[
      draw=titlebg,
      fill=titlebg,
      rotate=0,
      anchor=north west,
      text=white,
      font=\bfseries
    ]
    at (frame.north west)  
    {#1};
  }
}

\newtcolorbox{RP}[1][]{
  breakable,
  enhanced,
  arc=0pt,
  outer arc=0pt,
 colback=probg!05,
 colframe=probg,
  overlay unbroken and first={
    \node[
      draw=introbg,
      fill=probg,
      rotate=0,
      anchor=north west,
      text=white,
      font=\bfseries
    ]
    at (frame.north west)  
    {#1};
  }
}

\newtcolorbox{findings}[1][]{
  arc=0pt,
  outer arc=0pt,
  boxrule=0.6pt,
  colframe=black!45,
  colback=black!3,
  colbacktitle=black!12,
  coltitle=black,
  fonttitle=\bfseries\small,
  left=1.5mm, right=1.5mm, top=1mm, bottom=1mm,
  before skip=6pt, after skip=6pt,
  title={#1}
}

\begin{document}

\title{\paper}
\runningtitle{Ban, Restrict, or Permit? How AI Policies Shape OSS Workflows
and Contributor Engagement}
\author{Mike Liu\affmark{1}, Thomas G. Ruchti\affmark{2},
  Chris Brown\affmark{3,*}}
\affiliation{%
  \affmark{1}Department of Computer Science, University of California, Irvine\\
  \affmark{2}Pamplin College of Business, Virginia Tech\quad
  \affmark{3}Department of Computer Science, Virginia Tech}
\authornote{\affmark{*}Corresponding author.}

\emails{\email{huayul@uci.edu}, \quad\email{ruchti@vt.edu},\quad\email{dcbrown@vt.edu}}


\logo{\includegraphics[height=1.0cm]{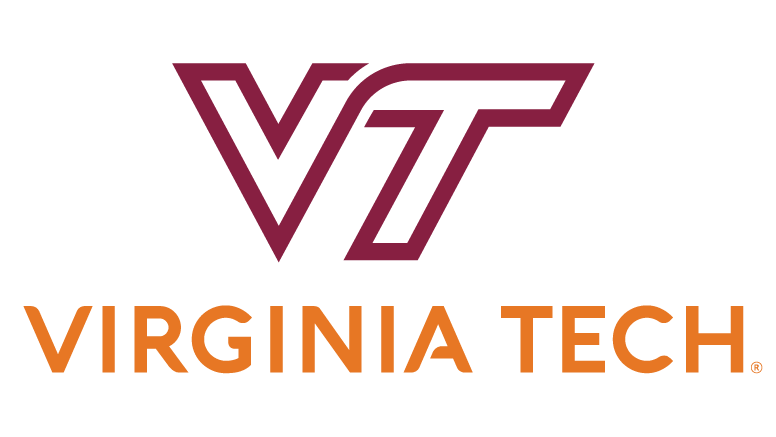}}
\runninglogo{\includegraphics[height=0.65cm]{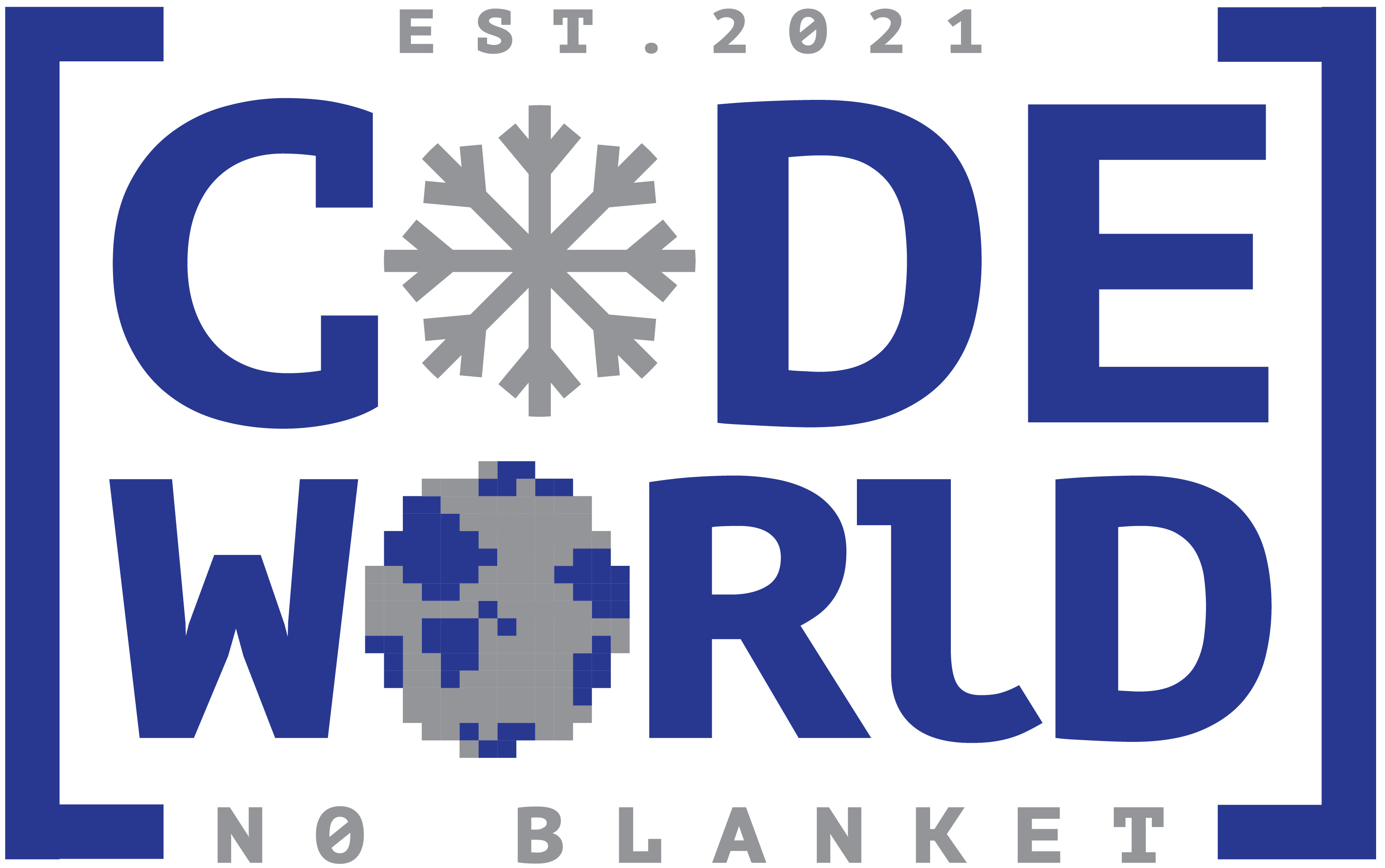}}
\banner{%
  \includegraphics[height=0.85cm]{assets/logo.png}%
  \hspace{0.25cm}%
  \raisebox{0.25cm}{\textcolor{bannerdark}{Code World,} \textcolor{bannerlight}{No Blanket}}}

\codelink{https://github.com/code-world-no-blanket/ai-policy-impact-replication}{https://github.com/code-world-no-blanket/ai-policy-impact-replication}

\maketitle

\begin{abstract}
Open-source projects increasingly receive contributions written with generative artificial intelligence (AI) tools, prompting the adoption of AI contribution policies that range from outright bans to disclosure requirements to open acceptance. Maintainers adopt these policies to control whether and how AI-generated content enters projects, yet evidence on whether these policies change how projects work or who participates in them is limited. Using data mined from 102 open-source GitHub repositories that adopted an AI contribution policy and 102 comparison repositories with no detected policy matched on project characteristics, we compare development workflow (\ie pull requests, merges, review and merge latency, etc.) and contributor engagement (\ie active contributors, newcomers, discussions, etc.) before and after adoption with a difference-in-differences design. Our results show no substantial changes in incoming work after adoption, and no detectable differences across banned, restrictive, or permissive policies. We observed adoption is followed by a short-lived surge of newcomers, with first-time contributors rising 44\% in the first four weeks before falling back to pre-adoption levels. These findings suggest that written AI policies, regardless of strictness, do not substantially alter project workflows or communities in the short term. 

\textbf{Keywords:} AI policies, open-source software, generative AI, mining software repositories
\end{abstract}


\section{Introduction}
\label{sec:introduction}

Generative artificial intelligence (AI) can now produce meaningful contributions to software projects. Developers increasingly use AI coding assistants and agents to explore codebases, plan code changes, edit files, run and generate tests, and open pull requests with little human involvement~\cite{popescu}. These capabilities are particularly important in open-source software (OSS), where contributions can come from individuals outside a project's organization and arrive directly in public repositories as code, issues, reviews, and other project activity.

Although AI can reduce the time and effort required to contribute to OSS projects~\cite{becker2025measuring,song2025impact}, increased contributions may create a bottleneck for project maintainers responsible for reviewing and integrating contributions~\cite{afroz2026aislopddosingopen}. Recent work suggests maintainers are overwhelmed by an influx of AI-generated contributions~\cite{baltes2026slop}, that require substantial human effort to verify, discuss, and integrate~\cite{feng2026uncharted,code_rabbit,agentflic}. For instance, the Linux Foundation reported 59\% of maintainers observed growing contribution volume since the rise of generative AI, with maintainers estimating 25\% of submissions were low-quality AI-generated contributions and 31\% for large projects~\cite{linuxfoundation2026oss}. 

Open-source projects are beginning to implement \textit{AI contribution policies} that formalize rules stating whether and under what conditions projects accept contributions produced and assisted by generative AI tools. Prior work explores dimensions of AI policies~\cite{chen2026makingaivisiblevanished,hora2026aipolicy,robles2026contribute} and configuration files~\cite{abubakar2026exploratorystudyagentplans,galster2026configuring} in open-source software projects. Other research measures how AI tools affect the productivity of individual developers~\cite{becker2025measuring} and reviewer burden~\cite{baltes2026slop,gao2026autopilot}. Chen et al.\ estimate how adopting a policy changes developer experiences, comparing 379 adopters with matched repositories over the eight weeks after adoption~\cite{chen2026makingaivisiblevanished}. However, to our knowledge, no study has followed how project workflows and contributor communities change over time around AI contribution policy adoption and the types of policies enacted. Our study aims to fill this gap.

We study three research questions (RQs):


\begin{description}
  \item[\textbf{RQ1:}] How does a project's development workflow progress in the presence of an AI contribution policy?
  \item[\textbf{RQ2:}] How does contributor engagement progress in the presence of an AI contribution policy?
  \item[\textbf{RQ3:}] How do these effects differ between banned, restrictive, and permissive policies?
\end{description}

To answer these questions, we collected GitHub data from 102 repositories that adopted an AI contribution policy and 102 comparison repositories with no detected AI policy, matched on project characteristics such as language, stars, and pull request volume. We verified each AI contribution policy, recording its type (\ie banned, restrictive, or permissive) and adoption date against the project's commit history, and built a repository-week panel around each adoption. For our evaluation, repository measures include: pull requests opened, merged, and closed without merging, the open pull-request backlog, review and merge latency, and CI outcomes (RQ1); and active, new, and returning contributors, first-time pull-request authors, and comment activity (RQ2). Our study compares policy repositories with matched non-AI policy comparison repositories in a difference-in-differences design, with each comparison repository receiving a stand-in adoption date drawn from the policy dates. For RQ3, we manually categorized AI contribution policies and measured the effects for each policy type by testing pairwise differences and trends across policy strictness.

Our results show that adopting an AI contribution policy is not followed by a detectable change in the primary workflow outcomes relative to matched repositories, with no detectable differences in pull requests opened, merged, or closed, time to first review, and continuous integration (CI) failures. Contributor engagement also showed no detectable change on average. However, though matched repositories followed the same workflow trends as policy repositories before adoption, policy repositories were gaining contributors faster pre-adoption. First-time pull request authors rose by 44\% in the first four weeks after policy adoption, before returning to their earlier levels. The three policy types do not differ substantially, showing no significant differences in trends across policy strictness. Based on our findings, we discuss implications for OSS project maintainers, who should not expect an AI policy to reduce their review load by itself, and contributors, in addition to motivating future work investigating AI-driven activity in open-source repositories.

\noindent This paper makes the following contributions:
\begin{itemize}
  \item Quasi-experimental estimates of how open-source development workflows and
    contributor engagement change after a project adopts an AI contribution
    policy, extending prior matched comparisons~\cite{chen2026makingaivisiblevanished}.
  \item A comparison of banned, restrictive, and permissive policies to inform
    maintainers deciding whether, and how strictly, to regulate AI-assisted
    contributions.
  \item A replication package with the data collection pipeline,
    repository-week panel, and analysis scripts.\footnote{\url{https://github.com/code-world-no-blanket/ai-policy-impact-replication}}
\end{itemize}



\section{Related Work}
\label{sec:related}

\subsection{AI-Assisted Contributions and Maintainer Workload}

Coding agents now contribute to codebases at scale~\cite{mazloomzadeh2026aicodingagentscontribute,watanabe2026agent,foutse-scale}. Li et al.\ assembled AIDev, a dataset of more than 456,000 pull requests created by five coding agents in 61,000 repositories, finding that projects accept agent pull requests less often than those of human developers~\cite{li2025aiteammates}. Gao et al.\ found that most repositories receiving AI-co-authored pull requests have no guidelines for coding agents, and that such pull requests from contributors without prior code ownership receive the least feedback, with about 80\% merged without explicit review~\cite{gao2026autopilot}. Developers describe reviewing low-effort AI-assisted contributions as a growing burden~\cite{baltes2026slop}, and maintainers report rising contribution volume together with a substantial share of low-quality AI-generated pull requests~\cite{linuxfoundation2026oss}. Feng et al.\ outline how generative AI may reshape software practices, documentation, community engagement, and governance in open-source communities~\cite{feng2026uncharted}. Controlled evidence also cautions against assuming productivity gains. Becker et al.\ randomly allowed or disallowed early-2025 AI tools on tasks of 16 experienced open-source developers, and allowing the tools increased completion time by 19\%~\cite{becker2025measuring}. While these studies examine AI tools and the contributions they produce, we study the rules projects adopt in response.

\subsection{Governance Documents and Newcomers}

AI policies join a longer list of governance documents studied in open source. Tourani et al.\ studied codes of conduct in open-source projects~\cite{tourani2017code}. Elazhary et al.\ found that in about 68\% of 53 projects with explicit contribution guidelines, the contribution process diverged significantly from the prescribed one~\cite{elazhary2019doasido}, indicating written rules and practice differ. Opdebeeck et al.\ explore Policy as Code, examining the maintenance and evolution of policy files in open-source repositories~\cite{rahman-pac}. Agarwal et al.\ investigate specification files to guide coding agents in GitHub repositories~\cite{sdd}. Newcomers face barriers when joining OSS projects~\cite{frluckaj2022gender,justin-onion,steinmacher2015social}, and AI can help onboard and streamline their first contributions~\cite{song2025impact,tan2025onboarding}. Prior work highlights the benefits of AI for providing personalized support~\cite{pandey2026issue} and reducing cognitive load~\cite{feng2026onboarding,johnson2026overload} for OSS project newcomers. AI contribution policies determine how and what contributors may submit, which could add to or relieve these barriers in OSS projects.

\subsection{AI Contribution Policies and Agent Configuration}

Several studies characterize AI contribution policies. Hora and Robbes examined 1,000 popular GitHub repositories and found 118 AI policies, of which 78\% allow AI-assisted contributions, 51\% require disclosure, and 74\% require human involvement~\cite{hora2026aipolicy}. Robles and German analyzed the stated rationales for such policies, including protecting maintainer attention, preserving accountability, and keeping learning paths open for newcomers, and proposed an AI Contribution Governance Framework~\cite{robles2026contribute}. A related line of work studies files that configure coding agents rather than instruct human contributors, such as context files, skills, and subagents~\cite{galster2026configuring}, agent plans~\cite{abubakar2026exploratorystudyagentplans}, and the testing guidance in \texttt{AGENTS.md} files~\cite{ardic2026uncovering}. In addition, prior work explores AI policies in educational settings to support student engagement with AI tools and prevent misuse~\cite{garousi2025encouraging,ghimire-policies,kharrufa2026policies}. We study rules addressed to OSS project contributors outlining the extent to which generative AI tools can be used for project contributions.

The closest study to ours is by Chen et al.~\cite{chen2026makingaivisiblevanished}. They identified 385 repositories that adopted an AI policy among 29,624 screened, described policies along five TRACE dimensions (transparency, responsibility, attribution, constraints, and enforcement), and matched 379 adopters to 887 never-treated repositories on eight weeks of pre-adoption activity. The eight weeks after adoption was associated with higher maintainer engagement and more active contributors, and policies emphasizing transparency and responsibility were associated with stronger outcomes than restrictive ones. We also compare adopters with matched non-adopters, yet our study differs. We match each adopter to one non-adopter on language, stars, pull request volume, and owner type, give the non-adopter a stand-in date drawn from the policy dates, and check the estimates against a second design that uses later adopters as controls. We follow repositories for a median of 28 weeks after adoption and up to 52. We also measure development workflow alongside engagement, and compare across a three-type classification of AI contribution policies.




\section{Data and Policy Identification}
\label{sec:data}

\subsection{Candidate Repository Discovery}

We mined GitHub to study how development workflows and contributor engagement change after an OSS project adopts an AI contribution policy, and how these changes differ across policy types. Candidate repositories, with and without AI policies, had to meet five criteria at the time of our search (October 2026):

\begin{enumerate}
    \item \textbf{The repository must not be a forked, archived, or mirrored project.}
    \item \textbf{The repository must have more than ten stars.}
    \item \textbf{The repository must have at least two contributors.}
    \item \textbf{The repository must be active in the last 60 days prior to data collection} (\eg a push since August 2026).
    \item \textbf{The repository must be at least six months old at the time of data collection} (\eg created before April 2026).
\end{enumerate}

These criteria select active, collaborative, and established projects and exclude personal or abandoned repositories~\cite{kalliamvakou2014promises}. The filters use current popularity and recent activity, so the pool is a screening population, not a probability sample of open-source projects~\cite{kalliamvakou2014promises}.

We searched for two signals of an AI contribution policy: a file named \texttt{AI\_POLICY.md} anywhere in a repository, or a \texttt{CONTRIBUTING.md} file that mentions one of 19 AI-related terms (\eg ``AI,'' ``LLM,'' ``coding agent''). Comparison candidates met the same five criteria and showed neither signal on their default branch: no \texttt{AI\_POLICY.md} file and no AI-related term in \texttt{CONTRIBUTING.md}. The search produced 903 candidate projects, 694 with an AI policy and 209 without. Table~\ref{tab:sample} describes the evaluation sample.

\subsection{Policy Sample Selection}

We selected 102 of the 694 policy candidates for our evaluation, 34 of each policy type (Section~\ref{sec:policytypes}). One author reviewed candidates by hand, coding each policy's type and verifying its adoption date against the policy's commit history. Banned policies were the scarcest type; we found 34 candidates that prohibit AI-generated contributions and have a verifiable adoption date. We therefore selected 34 repositories of each type, so that RQ3's type-specific effects have similar precision and no comparison is limited by a smaller group.

\begin{table}[t]
\centering
\caption{Evaluation sample of policy and matched comparison (Comp.) repositories.}
\label{tab:sample}
\footnotesize
\setlength{\tabcolsep}{3pt}
\begin{tabular}{lrrrrr}
\toprule
 & Banned & Restr. & Perm. & All & Comp. \\
\midrule
Repositories & 34 & 34 & 34 & 102 & 102 \\
Median stars & 6,662 & 5,787 & 3,655 & 4,160 & 5,830 \\
Median forks & 652 & 844 & 578 & 652 & 1,081 \\
Median PRs, prior yr & 196 & 156 & 414 & 246 & 195 \\
Active contr./wk & 6.3 & 4.8 & 7.8 & 6.4 & 4.4 \\
Org.-owned & 79\% & 85\% & 94\% & 86\% & 77\% \\
Median age (yrs) & 8.7 & 8.5 & 8.2 & 8.5 & 9.3 \\
Median ref.\ date & 2026-04 & 2026-04 & 2026-04 & 2026-04 & 2026-04 \\
Median post weeks & 26 & 28 & 28 & 28 & 26 \\
\bottomrule
\end{tabular}

\smallskip
\parbox{\columnwidth}{\scriptsize Stars, forks, owner, and age at the reference date. PRs: PRs opened in the 52 weeks before it. Active contributors: median over repositories of the mean weekly count in those weeks. Post weeks: fully observed weeks from the reference date to the panel end.}
\end{table}

\subsubsection{Policy eligibility and adoption dates}

Policy repositories contain a document in the repository stating rules for contributions to that project made with generative AI. Instructions addressed only to coding agents and incidental mentions of AI do not qualify. For each repository, we recorded the policy file at a pinned commit and verified the adoption date by hand based on the commit introducing the policy file to the project repository. Of the 102 policies, 44 appear in an \texttt{AI\_POLICY.md} file and 58 in \texttt{CONTRIBUTING.md}. Adoption dates ranged from August 2023 to September 2026, with a median in April 2026. Most adoptions are recent, and those repositories have a shorter period after adoption than before it. For our evaluation, 54 of the 102 dates allowed at least 26 weeks of follow-up and 11 allowed 52 weeks.

\subsubsection{Policy types}
\label{sec:policytypes}

The research team coded each policy into one of three types. \textbf{Banned} policies prohibit AI-generated contributions altogether (\eg ``\textit{AI-generated/assisted content is forbidden}''\footnote{\href{https://github.com/endless-sky/endless-sky/blob/3d6c8bb5988c168e5e7c903cf762fac293f50aa9/docs/CONTRIBUTING.md}{\texttt{endless-sky/endless-sky}}}) \textbf{Restrictive} policies accept AI-assisted contributions, but limit where or how contributors may use AI such as excluding AI-written issues, comments, communication, or agent-submitted pull requests (\eg ``\textit{The team welcomes the use of AI as a personal assistant...All issues and pull requests must be opened by a real person}''\footnote{\href{https://github.com/storybookjs/storybook/blob/7cbbd9ff5e13c70200c155a15076799bbf838105/CONTRIBUTING.md}{\texttt{storybookjs/storybook}}}). \textbf{Permissive} policies accept AI-assisted contributions without explicit restrictions to contributions, yet subject to disclosure, human accountability, or the project's ordinary quality standards (\eg ``\textit{AI tools can be pretty helpful for coding tasks...but if an AI wrote substantial parts of your code, just let us know}''\footnote{\href{https://github.com/ohmyzsh/ohmyzsh/blob/964ddf789b022b6958b27d02d7fa54f552de21e9/CONTRIBUTING.md\#a-note-on-ai-assisted-contributions}{\texttt{ohmyzsh/ohmyzsh}}}). 

\subsection{Comparison Repositories}
\label{sec:comparison}

We matched each policy repository to a comparison repository with no AI policy. As comparison repos have no adoption date, each received a stand-in reference date randomly assigned from three periods (before January 2026, January to April 2026, or after May 2026) based on its policy repository adoption date, shifted by up to 14 days to account for seasonal and platform-wide changes in both groups. We searched GitHub for each match applying the same filtering criteria, starting with the policy repositories with the most stars, which have the fewest look-alikes. Candidates had the policy repository's primary language and between two-thirds and 1.5 times its stars, widened to a third and three times when fewer than 20 repositories qualified. We chose candidates closest to the policy repository in pull request volume, then stars, then owner type (user or organization). We excluded matches that were themselves AI tools, judged by AI-related terms in the name or description, and those whose commits came mostly from bots. Of the 102 matched pairs, most shared a primary language ($n = 100$) and owner type ($n = 77$). 82 are within a factor of two in PR volume and a factor of three in stars. The matched repositories resembled the policy repositories (see Table~\ref{tab:sample}). 

We also drew 102 comparison repositories at random from 209 candidates without an AI policy found by the same search. These repositories were much smaller than the policy repositories (median 79 stars and 16 PRs in the year before the reference date), and they followed different trends before adoption. We report the random sample as a robustness check (see Section~\ref{sec:robustness}). The no-policy check examines the current head of the default branch, so it would miss a policy stored on other branches or that a project added and later removed before collection.

\subsection{Pilot Study}

We conducted a pilot study with sample of 26 policy repositories and 25 comparison repositories excluded from the evaluation sample and our results. Our matching tool paired each pilot comparison repository with a pilot policy repository on language, stars, and PR volume. We collected the pilot data between October 14 and 18, 2026, and used it to develop and test the data collection and analysis scripts, including on very large repositories such as \texttt{pytorch/pytorch}.

\subsection{Data Collection}

For each repository we collected pull requests (PRs) with their reviews, issues, releases, default-branch commits, continuous integration (CI) results, pull-request and issue comments, GitHub Discussions, first contributions over the repository's full history, star and fork histories, and repository and owner context, using the GitHub REST and GraphQL APIs. The collectors record each request and distinguish missing data from zero activity. We exclude bot accounts, identified by GitHub's bot type or a bot-like login, from all outcomes except releases and default-branch CI results, which projects often publish from automation accounts. We also exclude merge commits from commit and churn counts. We match people by lower-cased GitHub login. We collected the evaluation data between October 19 and 23, 2026.


\section{Research Methodology}
\label{sec:methodology}

We estimate how outcomes change after adoption by comparing policy repositories with matched comparison repositories with no policy, and we check this estimate against a design that compares each adopter with projects that adopt later.

\subsection{Repository-week Panel}

We align each repository $i$ on its reference date $T_i$: the adoption date for a policy repository and the stand-in date for a comparison repository. Event week $k=0$ is the seven days starting on $T_i$; weeks $k=-52,\dots,-1$ precede it and weeks $k=0,\dots,51$ follow it. We assign events to weeks by their UTC date. A repository's panel ends at the earliest date through which we observed all of its time-series sources, so recent adopters contribute fewer post-adoption weeks; we drop the partially observed final week. The main design uses all fully observed weeks: 15,936 repository-weeks, with a median of 27.5 post-adoption weeks per repository.

\subsection{Outcomes}

We fixed four primary outcomes, two per research question, before estimating effects (Table~\ref{tab:outcomes}). For RQ1, \emph{PRs opened} measures incoming work and \emph{hours to first review} measures how quickly maintainers respond, as review delays barriers for OSS contributors~\cite{10.1145/3756681.3756929}. For RQ2, \emph{active contributors} and \emph{first-time PR authors} measure participation~\cite{menghui}, which an AI policy could discourage or encourage.

\begin{table}[t]
\centering
\caption{Primary outcomes, measured per repository-week.}
\label{tab:outcomes}
\footnotesize
\setlength{\tabcolsep}{3pt}
\begin{tabular}{@{}p{0.25\columnwidth}p{0.08\columnwidth}p{0.60\columnwidth}@{}}
\toprule
Outcome & RQ & Definition \\
\midrule
PRs opened & RQ1 & Pull requests created in the week (all branches, drafts included) \\
Hours to first review & RQ1 & Median hours from opening to the first review by someone other than the author, over PRs opened in the week and reviewed by the panel end \\
Active contributors & RQ2 & Distinct people who committed, opened a PR, opened an issue, or reviewed another person's PR in the week \\
First-time PR authors & RQ2 & People whose first PR in the repository's full history falls in the week \\
\bottomrule
\end{tabular}
\end{table}

The secondary workflow outcomes are PRs merged, PRs closed without merging, the open-PR backlog at the end of the week, median hours to merge, median reviews per PR, PRs with changes requested, PRs whose final CI result failed, median PR size in changed lines, commits, lines added, issues opened and closed, and releases. The secondary engagement outcomes are newcomers (people whose first commit, PR, or issue falls in the week), returning contributors (active contributors who were also active in any of the 12 preceding weeks), PR authors, PR and issue comments, Discussions opened, and new stars and forks.

Three measurement choices affect how to read these outcomes. First, the latency outcomes are medians over PRs opened in a week and reviewed or merged by the panel end. Slow PRs from recent weeks are not yet reviewed or merged, so these medians are biased downward near the panel end; they are undefined in weeks without qualifying PRs. Second, the open-PR backlog counts all open PRs regardless of age. Third, returning contributors use a rolling 12-week window, so they do not measure the retention of a fixed group of pre-adoption contributors. The study plan also listed a backlog of PRs open for 30 days or more and the retention of such a fixed group; we did not construct either measure.

\subsection{Estimation}
\label{sec:estimation}

\paragraph{Main design: comparison with matched repositories}
Our main design compares the 102 policy repositories with their 102 matched comparison repositories, which have no AI policy, with all repositories aligned in event time. Each comparison repository resembles its partner in language, stars, PR volume, and owner type, and its stand-in date comes from a policy date in its partner's period (Section~\ref{sec:comparison}), so both groups cover the same calendar weeks. For each outcome $Y_{ik}$ of repository $i$ in event week $k$, we estimate
\begin{equation}
\mathrm{E}[Y_{ik}] = \exp\left(\alpha_i + \lambda_k + \mu_{m(i,k)} + \beta\, D_i \mathit{Post}_{ik}\right),
\label{eq:ppml}
\end{equation}
where $\alpha_i$ are repository fixed effects, $\lambda_k$ event-week fixed effects, $\mu_{m(i,k)}$ fixed effects for the calendar month of week $k$, $D_i$ indicates a policy repository, and $\mathit{Post}_{ik}=1$ for $k \geq 0$. We estimate Eq.~\eqref{eq:ppml} by Poisson pseudo-maximum likelihood (PPML)~\cite{santossilva2006log}, which handles the many weeks with zero counts, and cluster standard errors by repository. The quantity $100\,[\exp(\beta)-1]$ is the percentage change in the expected outcome of policy repositories after adoption, relative to the change in comparison repositories over the same event weeks. A repository whose outcome is zero in every week contributes nothing to a Poisson model, so the estimation sample varies by outcome; we report the repository-weeks behind each estimate.

The comparison repositories never adopt, so the estimate avoids the comparisons with already-treated units that bias two-way fixed effects estimators under staggered adoption~\cite{goodmanbacon2021difference,callaway2021difference}. The calendar-month effects, however, are estimated from all repositories, including policy repositories after adoption. The identifying assumption is that, without the policy, policy and comparison repositories would have followed parallel trends in expected outcomes on the multiplicative scale. Matching makes this assumption more plausible than it would be for arbitrary repositories, since projects of similar size and activity are more likely to share trends, but it does not guarantee it; we test it with the event study and the two alternative designs below.

\paragraph{Alternative design 1: reweighted comparison repositories}
Matched repositories still differ from the policy repositories in some characteristics, such as active contributors and organization ownership (Table~\ref{tab:sample}). We re-estimate Eq.~\eqref{eq:ppml} with entropy-balancing weights~\cite{hainmueller2012entropy}. The weights set the comparison repositories' means equal to the policy repositories' on six pre-adoption characteristics: PRs and PR authors per week (log scale), the change in PRs per week from the first to the second half of the pre-adoption year, stars at the reference date (log scale), age, and organization ownership. We report the effective number of comparison repositories under these weights.

\paragraph{Alternative design 2: comparison with later adopters}
This design drops the comparison repositories and compares each policy repository with policy repositories that have not yet adopted, using a stacked difference-in-differences design~\cite{cengiz2019effect}. We group policy repositories into cohorts by their month of adoption. Each cohort forms a stack with two parts: the cohort's repositories in weeks $-26$ to $11$ around their own adoption, and, as controls, the policy repositories that adopt after the cohort's last post-adoption week, observed over the same calendar weeks and only before their own adoption. We keep cohorts with at least three controls. For repository $i$ in stack $s$ and calendar week $t$, we estimate
\begin{equation}
\mathrm{E}[Y_{ist}] = \exp\left(\alpha_{is} + \gamma_{st} + \beta\, D_{is}\, \mathit{Post}_{ist}\right),
\label{eq:stacked}
\end{equation}
with repository-by-stack fixed effects $\alpha_{is}$ and calendar-week-by-stack fixed effects $\gamma_{st}$. Comparing adopters with projects that adopt a few months later holds constant whatever leads a project to write a policy. 

\subsection{Event Study}

The event study shows how each outcome moves before and after adoption. We replace the treatment indicator in Eqs.~\eqref{eq:ppml} and~\eqref{eq:stacked} with interactions between the treated-group indicator and four-week bins of event time, and we omit the four weeks before adoption (weeks $-4$ to $-1$) as the reference bin. A Wald test checks the pre-adoption bins jointly. In the main design, 26 bins cover weeks $-52$ to $51$, with 12 pre-adoption bins besides the reference. A small test statistic does not establish parallel trends, because such tests can have low power~\cite{roth2022pretest}, so we report each bin's estimate with its confidence interval. All 102 policy repositories contribute to each pre-adoption bin, but later bins rest on fewer repositories: 80 policy repositories reach weeks 12 to 15, 33 reach weeks 32 to 35, and 13 reach weeks 48 to 51.

\subsection{Policy Types (RQ3)}

For RQ3 we replace the single treatment indicator with one indicator per policy type and test the three pairwise differences. We adjust their $p$-values within each outcome with Holm's procedure~\cite{holm1979simple}. As a secondary summary, we estimate a linear trend in strictness (permissive $=0$, restrictive $=1$, banned $=2$), which assumes equal spacing between types. Projects choose their policy type, so a difference between types reflects both the policy and the projects that choose it.

\subsection{Inference and Robustness}

We adjust the $p$-values of the four primary outcomes with Holm's procedure~\cite{holm1979simple} and treat the secondary outcomes, which we do not adjust, as exploratory. We cluster standard errors by repository; the main design has 204 clusters, more than the number usually needed for reliable cluster-robust inference~\cite{cameron2015practitioner}. We ran six robustness checks:
(i) each design estimated by ordinary least squares (OLS) on $\log(1+Y)$ with the same fixed effects, whose coefficients describe the transformed outcome rather than percentage changes in the mean;
(ii) wild cluster bootstrap $p$-values with 9,999 replications for the primary outcomes of the main design~\cite{cameron2008bootstrap};
(iii) the two alternative designs;
(iv) a 24-week post-adoption window for the later-adopter design;
(v) Eq.~\eqref{eq:ppml} with the 102 randomly drawn, unmatched comparison repositories (Section~\ref{sec:comparison}) in place of the matched ones; and
(vi) the main design without one comparison repository, \texttt{oven-sh/bun}, whose PR volume rose several-fold after its stand-in date (Section~\ref{sec:robustness}).
We did not run two further checks from the study plan: excluding repositories whose policy covers only part of the repository, and excluding comparison repositories without pre-adoption PRs. The reweighted design addresses the second by reweighting on pre-adoption activity.

%

\section{Results}
\label{sec:results}


Our evaluation uses 204 repositories (102 policy and 102 matched comparison repositories) over 15,936 fully observed repository-weeks, with a median of 27.5 post-adoption weeks per repository (see Table~\ref{tab:analyzed}). All repositories have complete data except two: \texttt{ripienaar/free-for-dev} has issues disabled, and thus issue outcomes were not collected for this policy repository (banned); and one comparison repository, \texttt{amzxyz/rime-wanxiang}, lacks part of its commit sizes because collection hit GitHub's rate limit. One restrictive policy repository, \texttt{databuddy-analytics/Databuddy}, was deleted from GitHub after we collected its data.


\begin{table}[t]
\centering
\caption{Analyzed sample: repositories, median post-adoption weeks, and median weekly pre-adoption activity.}
\label{tab:analyzed}
\footnotesize
\IfFileExists{tables/sample.tex}{\begin{tabular}{lrrrr}
\toprule
Group & Repos & Post weeks & PRs/week & Contributors/week \\
\midrule
Comparison & 102 & 26 & 3.8 & 4.4 \\
Permissive & 34 & 28 & 8.0 & 7.8 \\
Restrictive & 34 & 28 & 3.0 & 4.8 \\
Banned & 34 & 25 & 3.8 & 6.3 \\
\bottomrule
\end{tabular}
}{\todo{\texttt{tables/sample.tex} is written by \texttt{aip analyze}.}}
\end{table}

\subsection{RQ1: Development Workflow}

Relative to matched comparison repositories, policy repositories show no significant change in either primary workflow outcome after adoption (Table~\ref{tab:effects}): PRs opened changed by $-22.4\%$ (95\% CI $-49.0\%$ to $+18.0\%$; $p=0.24$, Holm $p=0.71$), and hours to first review by $-17.8\%$ ($-44.2\%$ to $+20.9\%$; $p=0.32$, Holm $p=0.71$). One comparison repository accounts for most of the point estimate for PRs opened; without it, the estimate is $-3.6\%$ (Section~\ref{sec:robustness}).

None of the 13 secondary workflow outcomes changed significantly. PRs merged ($-21.5\%$), PRs closed without merging ($-6.0\%$), the open-PR backlog ($-25.1\%$), hours to merge ($+25.3\%$), reviews per PR ($-2.3\%$), PRs with changes requested ($+32.7\%$), PRs with a failing final CI result ($-32.9\%$), median PR size ($-35.9\%$), commits ($-9.9\%$), lines added ($+40.8\%$), issues opened ($-11.1\%$) and closed ($-15.0\%$), and releases ($+2.4\%$) all have $p > 0.10$. We treat the secondary results as exploratory, since they are 21 unadjusted outcomes.

\begin{figure*}[t]
\centering
\IfFileExists{figures/event_study.tex}{\input{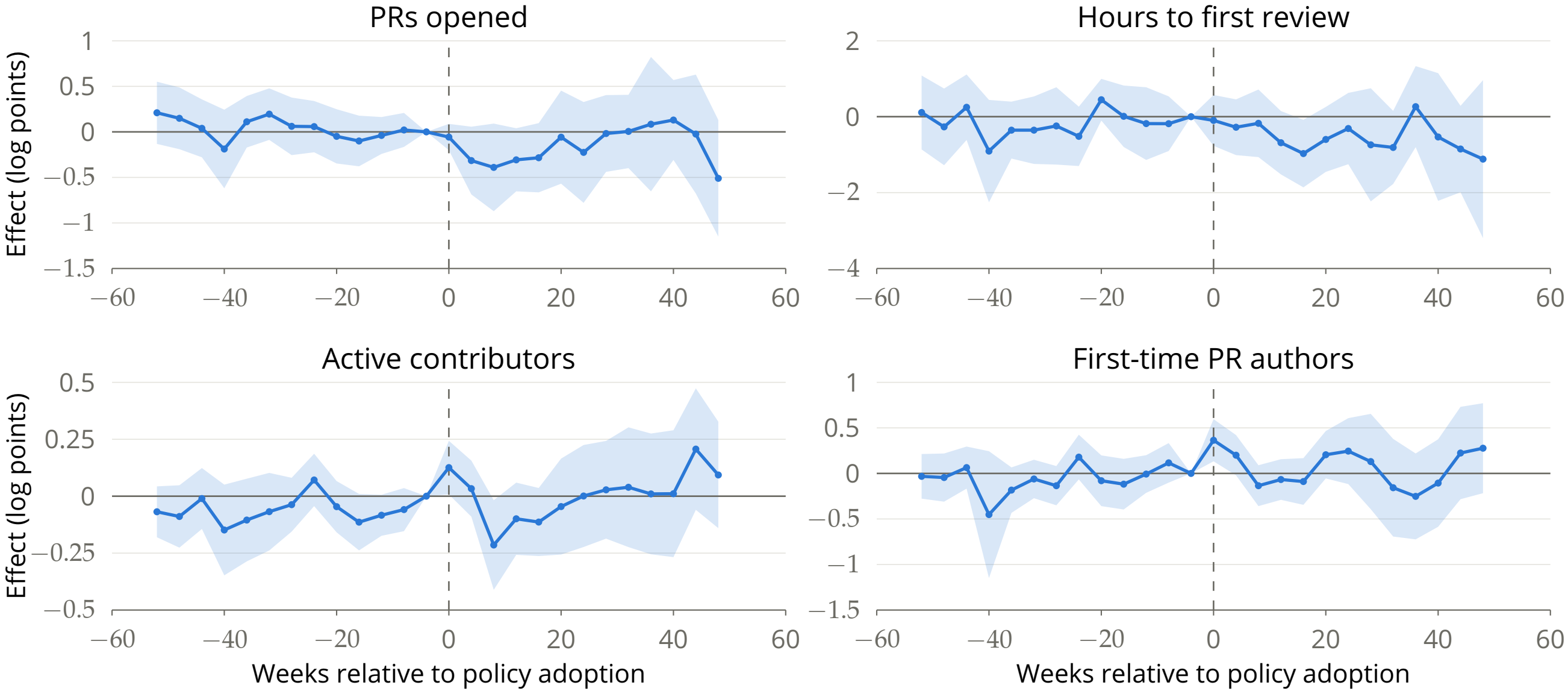}}{\fbox{\parbox{0.9\textwidth}{\centering\todo{\texttt{figures/event\_study.tex} is written by \texttt{aip analyze}.}}}}
\caption{Event-study estimates for the primary outcomes relative to matched comparison repositories, in four-week bins relative to the four weeks before adoption (Weeks $-4$ to $-1$), with 95\% confidence intervals. All 102 policy repositories contribute to each pre-adoption bin; 13 reach the last bin.}
\label{fig:eventstudy}
\end{figure*}

Policy and matched repositories followed parallel paths in the workflow outcomes before adoption (Fig.~\ref{fig:eventstudy}). The joint test of the 12 pre-adoption bins does not reject parallel trends for PRs opened ($p=0.18$) or hours to first review ($p=0.25$), and no pre-adoption bin is significant. After adoption, PRs opened fall 25\% to 32\% below the reference level in Weeks 4 to 19, though no bin is significant ($p \ge 0.08$), and move back toward it after Week 20. Hours to first review are below the reference level in most post-adoption bins; one bin, Weeks 16 to 19, is significant ($-62\%$).

\begin{findings}[Key Findings: RQ1 (Development Workflow)]
Compared with matched repositories without a policy, policy repositories show no detectable change in PRs opened ($-22\%$, 95\% CI $-49\%$ to $+18\%$) or hours to first review ($-18\%$, $-44\%$ to $+21\%$) after adoption, and no secondary workflow outcome changes significantly. The two groups followed parallel paths in these outcomes before adoption.
\end{findings}

\begin{table}[t]
\centering
\caption{Estimated change in each weekly outcome after adoption, relative to matched comparison repositories. $p_{\text{Holm}}$ adjusts the four primary outcomes for multiple testing.}
\label{tab:effects}
\footnotesize
\setlength{\tabcolsep}{3.5pt}
\IfFileExists{tables/effects.tex}{\begin{tabular}{@{}lrcl@{}}
\toprule
Outcome & Change (\%) & 95\% CI (\%) & $p$ \\
\midrule
\multicolumn{4}{@{}l}{\textit{Primary ($p_{\text{Holm}}$ in parentheses)}} \\
\quad PRs opened & $-22.4$ & [$-49$, $+18$] & 0.235 (0.706) \\
\quad Hours to first review & $-17.8$ & [$-44$, $+21$] & 0.319 (0.706) \\
\quad Active contributors & $+3.0$ & [$-11$, $+19$] & 0.685 (0.706) \\
\quad First-time PR authors & $+16.3$ & [$-6$, $+44$] & 0.163 (0.652) \\
\midrule
\multicolumn{4}{@{}l}{\textit{Secondary: workflow (RQ1)}} \\
\quad PRs merged & $-21.5$ & [$-44$, $+10$] & 0.156 \\
\quad PRs closed unmerged & $-6.0$ & [$-58$, $+108$] & 0.878 \\
\quad Open-PR backlog & $-25.1$ & [$-51$, $+15$] & 0.183 \\
\quad Hours to merge & $+25.3$ & [$-13$, $+79$] & 0.219 \\
\quad Reviews per PR & $-2.3$ & [$-17$, $+15$] & 0.780 \\
\quad PRs with changes requested & $+32.7$ & [$-23$, $+128$] & 0.305 \\
\quad PRs with CI failure & $-32.9$ & [$-59$, $+11$] & 0.117 \\
\quad PR size (lines) & $-35.9$ & [$-73$, $+50$] & 0.305 \\
\quad Commits & $-9.9$ & [$-34$, $+22$] & 0.501 \\
\quad Lines added & $+40.8$ & [$-18$, $+142$] & 0.217 \\
\quad Issues opened & $-11.1$ & [$-33$, $+17$] & 0.406 \\
\quad Issues closed & $-15.0$ & [$-42$, $+25$] & 0.410 \\
\quad Releases & $+2.4$ & [$-32$, $+54$] & 0.911 \\
\midrule
\multicolumn{4}{@{}l}{\textit{Secondary: engagement (RQ2)}} \\
\quad Newcomers & $+7.7$ & [$-11$, $+30$] & 0.445 \\
\quad Returning contributors & $+0.6$ & [$-14$, $+17$] & 0.943 \\
\quad PR authors & $+9.1$ & [$-4$, $+24$] & 0.199 \\
\quad PR comments & $-54.4$ & [$-81$, $+8$] & 0.075 \\
\quad Issue comments & $-16.6$ & [$-36$, $+8$] & 0.166 \\
\quad Discussions opened & $-9.0$ & [$-41$, $+40$] & 0.667 \\
\quad New stars & $+24.8$ & [$+4$, $+50$] & 0.019 \\
\quad New forks & $+8.1$ & [$-35$, $+79$] & 0.761 \\
\bottomrule
\end{tabular}
}{\todo{\texttt{tables/effects.tex} is written by \texttt{aip analyze}.}}
\end{table}

\subsection{RQ2: Contributor Engagement}

Neither primary engagement outcome changed significantly over the post-adoption period as a whole (Table~\ref{tab:effects}). Active contributors changed by $+3.0\%$ (95\% CI $-10.6\%$ to $+18.5\%$; $p=0.69$, Holm $p=0.71$), and first-time PR authors by $+16.3\%$ ($-5.9\%$ to $+43.7\%$; $p=0.16$, Holm $p=0.65$).

The engagement outcomes fail the pre-adoption test, so these averages need care. The joint test rejects parallel trends for active contributors ($p=0.004$) and first-time PR authors ($p=0.020$). No single pre-adoption bin is significant, but active contributors in policy repositories sit 1\% to 14\% below the reference level in 11 of the 12 earlier bins: relative to matched repositories, policy repositories were gaining contributors in the year before adoption. The later-adopter design, which passes the test, gives similar averages (Section~\ref{sec:robustness}).

 The event study shows some short-lived increases in engagement (Fig.~\ref{fig:eventstudy}). First-time PR authors rose by 44\% in Weeks 0 to 3 ($p<0.01$) and by 22\% in Weeks 4 to 7 ($p=0.08$); later bins are not significant. Active contributors were 13\% above the reference level in Weeks 0 to 3 ($p=0.04$) and 19\% below it in Weeks 8 to 11 ($p=0.03$), and later bins are not significant.

Among the secondary engagement outcomes, new stars rose by 24.8\% ($+3.7\%$ to $+50.3\%$; $p=0.019$). PR comments fell by 54.4\% ($p=0.075$), a change driven by the same comparison repository as PRs opened. Newcomers ($+7.7\%$), returning contributors ($+0.6\%$), PR authors ($+9.1\%$), issue comments ($-16.6\%$), Discussions opened ($-9.0\%$), and new forks ($+8.1\%$) are not distinguishable from zero. Returning contributors use a rolling 12-week window, so this null result says nothing about the retention of a fixed group of pre-adoption contributors.

\begin{findings}[Key Findings: RQ2 (Contributor Engagement)]
Compared with matched repositories without a policy, active contributors ($+3\%$) and first-time PR authors ($+16\%$) show no detectable change over the post-adoption period. First-time PR authors rise by 44\% in the first four weeks after adoption, and active contributors by 13\%; both return to their earlier level within a few weeks. Policy repositories were gaining contributors relative to matched repositories before adoption, so the engagement comparison rests on a weaker assumption than the workflow comparison.
\end{findings}

\subsection{RQ3: Policy Types}

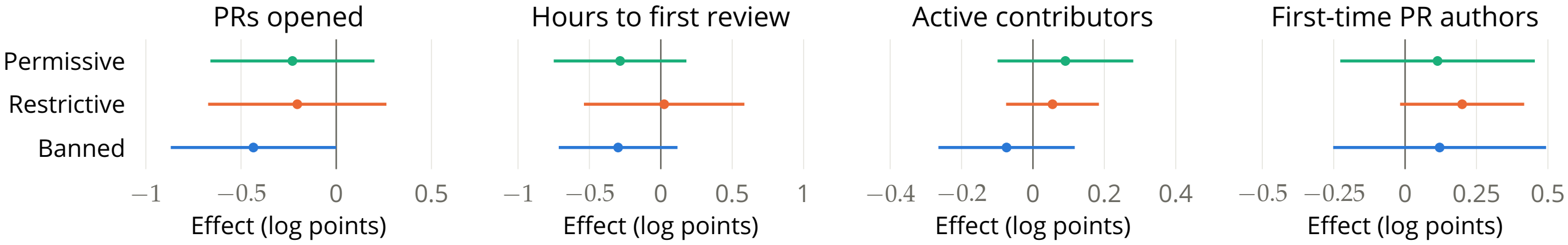
\begin{figure*}[t]
\centering
\IfFileExists{figures/policy_types.tex}{\begin{tikzpicture}[font=\scriptsize]
\definecolor{effect}{HTML}{2A78D6}
\definecolor{neutral}{HTML}{6B6A63}
\definecolor{grid}{HTML}{E4E3DD}
\definecolor{typepermissive}{HTML}{1BAF7A}
\definecolor{typerestrictive}{HTML}{EB6834}
\definecolor{typebanned}{HTML}{2A78D6}
\draw[grid, line width=0.3pt] (1.600,0) -- (1.600,1.500);
\node[anchor=north, text=neutral] at (1.600,-0.04) {$-1$};
\draw[grid, line width=0.3pt] (2.700,0) -- (2.700,1.500);
\node[anchor=north, text=neutral] at (2.700,-0.04) {$-0.5$};
\draw[grid, line width=0.3pt] (3.800,0) -- (3.800,1.500);
\node[anchor=north, text=neutral] at (3.800,-0.04) {0};
\draw[grid, line width=0.3pt] (4.900,0) -- (4.900,1.500);
\node[anchor=north, text=neutral] at (4.900,-0.04) {0.5};
\draw[neutral, line width=0.5pt] (3.800,0) -- (3.800,1.500);
\draw[typepermissive, line width=1pt] (2.346,1.250) -- (4.242,1.250);
\fill[typepermissive] (3.294,1.250) circle (1.6pt);
\node[anchor=east] at (1.500,1.250) {Permissive};
\draw[typerestrictive, line width=1pt] (2.320,0.750) -- (4.380,0.750);
\fill[typerestrictive] (3.350,0.750) circle (1.6pt);
\node[anchor=east] at (1.500,0.750) {Restrictive};
\draw[typebanned, line width=1pt] (1.888,0.250) -- (3.799,0.250);
\fill[typebanned] (2.843,0.250) circle (1.6pt);
\node[anchor=east] at (1.500,0.250) {Banned};
\node[anchor=base, font=\footnotesize] at (3.250,1.650) {PRs opened};
\node[anchor=north] at (3.250,-0.4) {Effect (log points)};
\draw[grid, line width=0.3pt] (5.900,0) -- (5.900,1.500);
\node[anchor=north, text=neutral] at (5.900,-0.04) {$-1$};
\draw[grid, line width=0.3pt] (6.725,0) -- (6.725,1.500);
\node[anchor=north, text=neutral] at (6.725,-0.04) {$-0.5$};
\draw[grid, line width=0.3pt] (7.550,0) -- (7.550,1.500);
\node[anchor=north, text=neutral] at (7.550,-0.04) {0};
\draw[grid, line width=0.3pt] (8.375,0) -- (8.375,1.500);
\node[anchor=north, text=neutral] at (8.375,-0.04) {0.5};
\draw[grid, line width=0.3pt] (9.200,0) -- (9.200,1.500);
\node[anchor=north, text=neutral] at (9.200,-0.04) {1};
\draw[neutral, line width=0.5pt] (7.550,0) -- (7.550,1.500);
\draw[typepermissive, line width=1pt] (6.313,1.250) -- (7.846,1.250);
\fill[typepermissive] (7.080,1.250) circle (1.6pt);
\draw[typerestrictive, line width=1pt] (6.662,0.750) -- (8.516,0.750);
\fill[typerestrictive] (7.589,0.750) circle (1.6pt);
\draw[typebanned, line width=1pt] (6.371,0.250) -- (7.743,0.250);
\fill[typebanned] (7.057,0.250) circle (1.6pt);
\node[anchor=base, font=\footnotesize] at (7.550,1.650) {Hours to first review};
\node[anchor=north] at (7.550,-0.4) {Effect (log points)};
\draw[grid, line width=0.3pt] (10.200,0) -- (10.200,1.500);
\node[anchor=north, text=neutral] at (10.200,-0.04) {$-0.4$};
\draw[grid, line width=0.3pt] (11.025,0) -- (11.025,1.500);
\node[anchor=north, text=neutral] at (11.025,-0.04) {$-0.2$};
\draw[grid, line width=0.3pt] (11.850,0) -- (11.850,1.500);
\node[anchor=north, text=neutral] at (11.850,-0.04) {0};
\draw[grid, line width=0.3pt] (12.675,0) -- (12.675,1.500);
\node[anchor=north, text=neutral] at (12.675,-0.04) {0.2};
\draw[grid, line width=0.3pt] (13.500,0) -- (13.500,1.500);
\node[anchor=north, text=neutral] at (13.500,-0.04) {0.4};
\draw[neutral, line width=0.5pt] (11.850,0) -- (11.850,1.500);
\draw[typepermissive, line width=1pt] (11.441,1.250) -- (13.009,1.250);
\fill[typepermissive] (12.225,1.250) circle (1.6pt);
\draw[typerestrictive, line width=1pt] (11.540,0.750) -- (12.612,0.750);
\fill[typerestrictive] (12.076,0.750) circle (1.6pt);
\draw[typebanned, line width=1pt] (10.758,0.250) -- (12.333,0.250);
\fill[typebanned] (11.545,0.250) circle (1.6pt);
\node[anchor=base, font=\footnotesize] at (11.850,1.650) {Active contributors};
\node[anchor=north] at (11.850,-0.4) {Effect (log points)};
\draw[grid, line width=0.3pt] (14.500,0) -- (14.500,1.500);
\node[anchor=north, text=neutral] at (14.500,-0.04) {$-0.5$};
\draw[grid, line width=0.3pt] (15.325,0) -- (15.325,1.500);
\node[anchor=north, text=neutral] at (15.325,-0.04) {$-0.25$};
\draw[grid, line width=0.3pt] (16.150,0) -- (16.150,1.500);
\node[anchor=north, text=neutral] at (16.150,-0.04) {0};
\draw[grid, line width=0.3pt] (16.975,0) -- (16.975,1.500);
\node[anchor=north, text=neutral] at (16.975,-0.04) {0.25};
\draw[grid, line width=0.3pt] (17.800,0) -- (17.800,1.500);
\node[anchor=north, text=neutral] at (17.800,-0.04) {0.5};
\draw[neutral, line width=0.5pt] (16.150,0) -- (16.150,1.500);
\draw[typepermissive, line width=1pt] (15.401,1.250) -- (17.649,1.250);
\fill[typepermissive] (16.525,1.250) circle (1.6pt);
\draw[typerestrictive, line width=1pt] (16.092,0.750) -- (17.526,0.750);
\fill[typerestrictive] (16.809,0.750) circle (1.6pt);
\draw[typebanned, line width=1pt] (15.319,0.250) -- (17.779,0.250);
\fill[typebanned] (16.549,0.250) circle (1.6pt);
\node[anchor=base, font=\footnotesize] at (16.150,1.650) {First-time PR authors};
\node[anchor=north] at (16.150,-0.4) {Effect (log points)};
\end{tikzpicture}}{\fbox{\parbox{0.9\textwidth}{\centering\todo{\texttt{figures/policy\_types.tex} is written by \texttt{aip analyze}.}}}}
\caption{Estimated change in the primary outcomes after adoption by policy type, relative to matched comparison repositories, with 95\% confidence intervals.}
\label{fig:types}
\end{figure*}

The three policy types do not differ detectably on any primary outcome: no pairwise contrast survives the Holm adjustment (Table~\ref{tab:types}, Fig.~\ref{fig:types}). A significant estimate for one type next to a non-significant one for another does not establish a difference between them; only the contrasts test that.

Bans are followed by the largest drop in PRs opened ($-35.3\%$, $p=0.050$), against $-20.6\%$ for permissive and $-18.5\%$ for restrictive policies. The contrasts between banned and the other types are $-18.5\%$ against permissive and $-20.6\%$ against restrictive policies (Holm $p=0.31$ for both). For active contributors, banned policies have the only negative estimate ($-7.1\%$, against $+9.5\%$ for permissive and $+5.6\%$ for restrictive policies); the contrasts with banned policies are $-15.2\%$ and $-12.1\%$ (Holm $p=0.33$ for both). Hours to first review fell after banned ($-25.8\%$) and permissive policies ($-24.8\%$) and rose slightly after restrictive policies ($+2.4\%$), with no significant estimate or contrast (Holm $p \ge 0.65$). First-time PR authors rose after all three types, most after restrictive policies ($+22.1\%$, $p=0.072$), with no difference between types (Holm $p=1.00$). The linear trend in strictness is not significant for any primary outcome; it comes closest for active contributors ($-7.8\%$ per step, $p=0.12$).

Projects choose their policy type, so any difference between types would reflect both the policy and the projects that adopt it.

\begin{findings}[Key Findings: RQ3 (Policy Types)]
The three policy types do not differ detectably: no pairwise contrast survives the Holm adjustment, and strictness shows no significant trend. Bans are followed by the largest drop in PRs opened ($-35\%$) and the only decline in active contributors ($-7\%$), but these differences from the other types are not statistically reliable.
\end{findings}

\begin{table}[t]
\centering
\caption{Estimated change in the primary outcomes after adoption by policy type, relative to matched comparison repositories. Strictness trend: change per step from permissive to restrictive to banned. $^{*}p<0.05$, unadjusted.}
\label{tab:types}
\footnotesize
\IfFileExists{tables/policy_types.tex}{\resizebox{\columnwidth}{!}{\begin{tabular}{lrrrr}
\toprule
Outcome & Permissive & Restrictive & Banned & Strictness trend \\
\midrule
PRs opened & $-20.6\%$ & $-18.5\%$ & $-35.3\%^{*}$ & $-7.6\%$ \\
Hours to first review & $-24.8\%$ & $+2.4\%$ & $-25.8\%$ & $-1.6\%$ \\
Active contributors & $+9.5\%$ & $+5.6\%$ & $-7.1\%$ & $-7.8\%$ \\
First-time PR authors & $+12.0\%$ & $+22.1\%$ & $+12.9\%$ & $+0.5\%$ \\
\bottomrule
\end{tabular}
}}{\todo{\texttt{tables/policy\_types.tex} is written by \texttt{aip analyze}.}}
\end{table}

\subsection{Robustness}
\label{sec:robustness}

No design or check finds a significant change in a primary outcome after the Holm adjustment (Table~\ref{tab:designs}). The designs differ in their point estimates for PRs opened and hours to first review, and in which outcomes pass the pre-adoption test.

\paragraph{Functional form} OLS on $\log(1+Y)$ gives no significant estimate for primary outcomes (all $p \ge 0.07$), and the wild cluster bootstrap $p$-values agree with the analytical ones.

\paragraph{One outlying comparison repository} After its stand-in date, \texttt{oven-sh/bun}, the match for \texttt{rust-lang/rust}, went from about 130 PRs a week to between 500 and 1,400, opened by 12 to 30 authors a week. This pattern suggests PRs opened by AI coding agents or other automation under human accounts, which our bot filter does not detect. Without this repository, PRs opened change by $-3.6\%$ ($-29.6\%$ to $+31.9\%$) instead of $-22.4\%$, and PR comments by $+0.4\%$ instead of $-54.4\%$. The other primary outcomes move little (hours to first review $-17.7\%$, active contributors $-0.1\%$, first-time PR authors $+13.5\%$), and the engagement outcomes still fail the pre-adoption test ($p=0.018$ and $p=0.029$).

\paragraph{Reweighted comparison repositories} Entropy balancing removes the remaining differences between policy and matched repositories, the largest of which are in organization ownership and PR authors per week, while keeping 85 effective comparison repositories. The estimates and pre-adoption tests stay close to the main design (Table~\ref{tab:designs}), so balancing levels of activity does not balance engagement trends.

\paragraph{Later adopters as controls} This design uses 71 policy repositories as treated units, in 12 monthly cohorts from May 2025 to June 2026, and 94 policy repositories as controls, over Weeks $-26$ to $11$. It passes the pre-adoption test for all four primary outcomes and finds no detectable change in any of them (Holm-adjusted $p \ge 0.41$; Table~\ref{tab:designs}). Its engagement estimates are close to the main design, which suggests that the main design\'s failed pre-adoption test does not bias these averages much, and its event study shows the same short-lived rise in first-time PR authors ($+38\%$ in Weeks 0 to 3, $p=0.003$; $+29\%$ in Weeks 4 to 7, $p=0.002$). Its estimates for PRs opened and hours to first review are positive where the main design\'s are negative, but this design covers only 12 post-adoption weeks and neither estimate is significant. A 24-week window gives the same conclusions (Holm-adjusted $p \ge 0.65$).

\paragraph{Unmatched comparison repositories} With the 102 randomly drawn comparison repositories in place of the matched ones, no estimate is significant after the Holm adjustment, but the pre-adoption test rejects for three of the four primary outcomes ($p \le 0.003$; $p=0.083$ for PRs opened). The unmatched repositories, with a median of 79 stars against 4,160, were on different paths from the policy repositories; matching removes this difference for the workflow outcomes and reduces it for the engagement outcomes.

\begin{table*}[t]
\centering
\caption{Estimated change in the primary outcomes after adoption under each design. $p_{\text{pre}}$: $p$-value of the pre-adoption trend test; a small value means the two groups diverged before adoption. $^{*}p<0.05$, unadjusted.}
\label{tab:designs}
\footnotesize
\IfFileExists{tables/designs.tex}{\begin{tabular}{lrrrrrr}
\toprule
 & \multicolumn{2}{c}{Matched (main)} & \multicolumn{2}{c}{Reweighted matched} & \multicolumn{2}{c}{Later adopters} \\
Outcome & Change & $p_{\text{pre}}$ & Change & $p_{\text{pre}}$ & Change & $p_{\text{pre}}$ \\
\midrule
PRs opened & $-22.4\%$ & 0.182 & $-18.9\%$ & 0.234 & $+2.4\%$ & 0.192 \\
Hours to first review & $-17.8\%$ & 0.254 & $-21.7\%$ & 0.252 & $+25.8\%$ & 0.807 \\
Active contributors & $+3.0\%$ & 0.004 & $+5.7\%$ & 0.001 & $+5.1\%$ & 0.091 \\
First-time PR authors & $+16.3\%$ & 0.020 & $+23.7\%^{*}$ & 0.004 & $+16.2\%$ & 0.504 \\
\bottomrule
\end{tabular}
}{\todo{\texttt{tables/designs.tex} is written by \texttt{aip analyze}.}}
\end{table*}


\section{Discussion}
\label{sec:discussion}

We observed an AI contribution policy is not followed by a detectable change in development workflow and contributor engagement relative to matched repositories without a policy (RQ1, RQ2). Moreover, policy strictness does not differ detectably (RQ3). We interpret these results in terms of efficiency over two horizons. In the short run, efficiency is the throughput of a project's existing workflow (\eg how many contributions arrive, how quickly maintainers review them, and how many they merge). In the long run, efficiency depends on whether a project keeps the people who sustain it (\eg whether newcomers and maintainers stay). Based on our findings, we provide implications for maintainers, contributors, and researchers. 

\subsection{Implications for Maintainers}

Adopting a policy was not followed by a detectable change in development workflow. Pull requests opened, hours to first review, merges, closures without merge, and the open backlog do not change detectably against matched repositories, and there was no significant difference across policy types. Our intervals still allow large changes: pull requests opened could fall by 49\% or rise by 18\%. Reading these outcomes together helps explain any single one. Fewer pull requests after a ban, for example, could reflect deterred low-effort submissions, undisclosed AI use, or departing contributors. Because arrivals, merges, closures, and the backlog all hold steady, we find no sign that policies filtered out work maintainers would have rejected or drove contributions away. A stable count can still hide offsetting changes, such as fewer AI-generated submissions balanced by more human ones.

AI tools change the economics of contributing to open source. They lower the cost of producing a contribution, but they can raise the price of judging one, and maintainers cannot tell from a PR alone how much care went into it. This is a problem of quality uncertainty~\cite{akerlof1970lemons}. An AI contribution policy is an institution that a project adopts to manage these costs~\cite{ostrom1990governing}. A ban lowers screening costs by excluding a class of contributions, a disclosure requirement asks contributors to signal how they produced their work~\cite{spence1973signaling}, and a restrictive policy combines both. In the short run, efficiency is the throughput of a project's existing workflow. Over a median of 28 weeks after adoption, policies of all three types leave throughput and review latency unchanged, so a policy does not appear to buy or cost short-run efficiency.

For maintainers, our results give a baseline rather than a recommendation. Maintainers considering a policy should not expect it to reduce their review load by itself, and reviews do not slow detectably after adoption, so a policy does not appear to add review overhead either. Our data also do not support recommending one policy type over another. Bans are followed by the largest drop in pull requests opened ($-35\%$), but no contrast survives the multiple-testing adjustment, and with 34 repositories per type the study can detect only large differences. Projects also choose their policy, so a difference between types would describe projects that adopted different rules, not the effect a given project would see from switching rules. Throughput does not measure software quality or maintainers' workload in hours, so our results cannot by themselves establish whether a policy makes a project more sustainable.

\subsection{Implications for Contributors}

The clearest change we observe is a rise in first-time pull-request authors right after adoption: 44\% in Weeks 0 to 3 against matched repositories and 38\% against later adopters. After Week 7, first-time authors return to their earlier level, so the average over the whole post-adoption period ($+16\%$) is not significant. Active contributors show no detectable change; bans are followed by the only decline ($-7\%$), which is not significant. Two explanations fit this short-lived rise. A new policy may signal that maintainers welcome contributions under clear rules, or projects may publish a policy alongside other changes, such as a release or a contributing guide, that attract newcomers. Our designs cannot separate the two.

For a project, the question is whether these newcomers stay. Long-run efficiency depends on keeping the volunteers who contribute for reputation, learning, and use value~\cite{barcomb,lerner2002simple}, and policy types may differ in how well they do so. Policy types also affect contributors in different ways. For instance, a ban may spare reviewers from low-effort submissions but turn away contributors who use AI in their ordinary work, including the newcomers projects need~\cite{feng-need}. However, a permissive policy may keep them but may also leave maintainers with more submissions to triage, causing stress and burnout~\cite{stress,baltes2026slop}. Robles et al.\ report maintainers justify policies by these same concerns~\cite{robles2026contribute}. In our study, the rise in first-time authors does not become lasting participation, so whether policies help projects keep the contributors they attract remains open.

For contributors, our results suggest that a policy does not make a project harder to contribute to. After adoption, projects review pull requests about as quickly as before and merge and close about as many, and we find no detectable difference between bans, restrictive policies, and permissive policies. A policy instead tells contributors what a project expects: whether it accepts AI-assisted work and whether contributors must disclose it. Contributors who read the policy and disclose as it asks give maintainers the signal the policy was written to obtain, which may lower the cost of judging their work. Our data describe project-level counts, so they cannot show whether a given AI-assisted pull request is more or less likely to be merged under a given policy.

\subsection{Implications for Researchers}

Our comparisons show that the choice of controls can change the estimated effect of a governance change. A random sample of repositories without a policy followed different trends before adoption and gave different estimates, while matched repositories and later adopters led to the same conclusions. One matched repository, \texttt{oven-sh/bun}, received several times more PRs each week after its stand-in date from a stable number of authors, and it moves our estimate for PRs opened from $-4\%$ to $-22\%$. Moreover, a project without an AI policy may still use AI heavily, and the projects that use AI agents most may be the least likely to govern them. Studies of governance changes should therefore match non-adopters on size and activity, screen them for AI-driven surges in activity, which login-based bot filters miss, and check the result against a design that holds the decision to adopt constant.

Short-run measurements can also mislead about long-run effects. When organizations adopt new technologies, measured productivity can fall at first while they invest in complementary practices, and rise later~\cite{brynjolfsson2021jcurve}. Policy adoption offers a recurring look into how a project organizes its work, so researchers can follow the same projects to test whether rules that look neutral over months shape who stays and who joins over years.



\section{Threats to Validity}
\label{sec:threats}

\textbf{Internal validity.} Projects adopt a policy often in response to events that also affect our outcomes, such as a surge of low-quality AI-generated pull requests or a change in maintainers. However, matching on language, stars, pull-request volume, and owner type does not hold constant whatever leads a project to write a policy. The pre-adoption tests reject parallel trends for engagement outcomes (Section~\ref{sec:results}), and tests that pass can still miss diverging trends~\cite{roth2022pretest}. The later-adopter design holds the decision to adopt constant and passes every pre-adoption test, but its controls may anticipate their own upcoming policy. Comparison repositories may also use AI heavily without a policy, and our bot filter does not detect pull requests that agents open under human accounts, as in \texttt{oven-sh/bun}. Neither design separates the policy from events that coincide with the adoption date, and an announcement before the policy file was committed would let effects begin before event Week~0. The no-policy check for comparison repositories examines only the current default branch.

\textbf{Construct validity.} A written policy is not evidence of enforcement or compliance, and some contributors may stop disclosing AI use. Adoption dates mark when a rule appeared in a repository file, not when contributors learned of it. Policy files outside the repository root, including one in a vendored dependency, may not govern the host project. Our three policy types compress differences in disclosure, attribution, and enforcement. Our measures depend on GitHub traces: bot detection relies on account type and login patterns; commit authors without a linked account cannot be matched to their pull requests and may be counted twice; reviews are limited to the first 30 per pull request; latency medians are conditional on a review or merge being observed and are biased downward near the panel end; and CI outcomes exist only for projects that report CI to GitHub. Changes made outside GitHub, such as reviews in external tools, are invisible.

\textbf{External validity.} We inherit the standard limitations of mining OSS projects from GitHub~\cite{kalliamvakou2014promises}. Our repositories are popular, active, mostly organization-owned GitHub projects found by searching for specific policy files, so our results may not extend to small projects, to policies stated elsewhere (\eg on a website or mailing list), or to other code hosting platforms. Equal sampling across policy types over-represents bans relative to their prevalence~\cite{hora2026aipolicy}. Most adoptions are recent, so the main design follows adopters for a median of 28 weeks, and only 13 policy repositories reach the last event-time bin. The later-adopter design follows adopters for only 12 weeks and excludes the 31 adopters without later adopters as controls, mostly those from July to September 2026. Effects that appear after our window fall outside our estimates.

\textbf{Conclusion validity.} The main design includes 34 policy repositories per type, so policy-type contrasts are imprecise, and a non-significant contrast is not evidence of equal effects. Standard errors are clustered by repository with 204 clusters, and wild cluster bootstrap $p$-values for the primary outcomes agree with the analytical ones; the bootstrap could not be applied to the later-adopter design. Holm's adjustment covers the four primary outcomes and, separately, the three contrasts per outcome; the many secondary outcomes are not adjusted and invite chance findings. Poisson models drop repositories with all-zero outcomes, so samples differ across outcomes.


\section{Future Work}
\label{sec:future}

Future directions of this work include:

\paragraph{Longitudinal Studies} Following recent adopters for a year or more would show whether the short-lived rise in first-time contributors leads to lasting participation, and whether policies affect the long-run efficiency outcomes that a few months cannot capture, such as contributor retention and maintainer turnover. As more projects adopt policies, both designs will have longer windows, and the later-adopter design more cohorts. Linking repository traces to enforcement, such as PRs closed with a reference to the policy, would separate a rule's text from its practice. Measuring software quality and maintainers' review effort would connect workflow changes to the sustainability concerns that motivate these policies.

\paragraph{Studies with maintainers} Interviews and surveys with maintainers can explain why projects adopt a policy and why they choose a particular type. We plan to ask: what prompted the policy, such as a surge of low-quality pull requests, a specific incident, or a community discussion; how maintainers enforce it in daily review; and whether their review workflow, triage practices, or workload changed afterward. These accounts can test the mechanisms our trace data cannot observe, such as whether a policy reduces screening effort even when the number of pull requests stays the same.

\paragraph{Studies with contributors} Surveys and interviews with contributors can show whether policies change how they work and whether they choose to contribute. We plan to ask whether contributors notice and read a project's policy, whether it changes how they use AI tools or disclose that use, and whether it influences their decision to contribute to the project or to stop. Recruiting both first-time contributors who arrived after adoption and contributors who were active before it would help explain the short-lived rise we observe. Combining these responses with repository traces would link contributors' stated decisions to their observed behavior.


\section{Conclusion}
\label{sec:conclusion}

OSS projects increasingly receive AI-generated contributions, now regulated by AI contribution policies. We studied how open-source development workflows and contributor engagement change after a project adopts an AI contribution policy, using a repository-week panel of 102 policy repositories to compare projects with banned, restrictive, and permissive policies, and 102 matched comparison repositories with no AI policy. We found AI contribution policies in OSS have minimal workflow impact, and policy type made no detectable difference. However, first-time pull request authors grew shortly after policy adoption, then normalized. Our results provide insights for OSS project maintenance and contributions in AI-driven software development.


\section*{Data Availability}

Data is available at \url{https://anonymous.4open.science/r/ai-policy-impact-replication-8301/}. 

\section*{Acknowledgment}

\texttt{claude-opus-5.5} and Claude Code were used in this work. The authors take full responsibility for all content.

\bibliographystyle{abbrv}
\bibliography{references}

\end{document}